\documentclass[11pt,a4paper]{article}
\usepackage[T1]{fontenc}
\usepackage{lmodern}
\usepackage{amsmath,amssymb,bm}
\usepackage[margin=27mm]{geometry}
\usepackage[round,authoryear]{natbib}
\usepackage[hidelinks]{hyperref}
\usepackage{microtype}
\usepackage{enumitem}
\usepackage{pgfplots}
\usepgfplotslibrary{groupplots}
\pgfplotsset{compat=1.18}
\newcommand{\dd}{\mathrm{d}}
\newcommand{\e}{\mathbf e}
\newcommand{\B}{\mathbf B}
\newcommand{\J}{\mathbf J}
\newcommand{\A}{\mathbf A}
\newcommand{\vct}{\mathbf v}
\newcommand{\sgn}{\operatorname{sgn}}

\title{Magnetostatics: A Surprisingly Simple Failure of Determinism} \author{Oliver Passon\\
School of Mathematics and Natural Sciences\\
University of Wuppertal, Germany\\
\texttt{passon@uni-wuppertal.de}}
\date{}
\begin{document}
\maketitle
\begin{abstract}
The modern debate about Lipschitz indeterminism in classical physics was prompted by Norton's dome, in which a particle initially at rest on a frictionless surface may begin to move at an arbitrary later instant. Fletcher subsequently extended the phenomenon to electrostatics and relativistic spacetime theory. We present two magnetostatic counterparts. In the first, an initially moving point charge may depart from a rectilinear trajectory at an arbitrary instant while its speed remains constant. In the second, an ideal magnetic dipole initially at rest admits non-unique motions in a continuously differentiable magnetic field generated by a continuous current density. Both examples satisfy the magnetostatic Maxwell equations (in the first case in the distributional sense) and admit localization to fields of finite energy. They illustrate the significance of the nature of the field-particle coupling, in addition to the regularity of the field and its sources, for the determinacy of test-particle motion.
\end{abstract}

\section{Introduction}

In a now familiar example, \citet{Norton2003,Norton2008} challenged the widespread identification of classical mechanics with deterministic physics. A point particle moves without friction on a rotationally symmetric dome in a homogeneous gravitational field. By choosing the shape of the dome appropriately, Norton obtains the radial equation of motion
\begin{equation}
    \ddot r=b\sqrt r,\qquad b>0,
    \label{eq:dome}
\end{equation}
where $r$ is the distance from the apex measured along the surface, and $b$ is a dimensional constant. For the initial conditions $r(0)=\dot r(0)=0$, Eq.~(\ref{eq:dome}) admits the stationary solution as well as a family of solutions parametrized by an arbitrary departure time $T\geq 0$:
\begin{equation}
    r_T(t)=\begin{cases}
        0,&0\leq t\leq T,\\
        \dfrac{b^2}{144}(t-T)^4,&t>T.
    \end{cases}
    \label{eq:dome_sol}
\end{equation}
The solutions describe motion on the dome for as long as they remain within the domain of the model. The mathematical phenomenon, which has nineteenth-century precedents \citep{vanStrien2014}, arises in an initial-value problem whose vector field is continuous but not locally Lipschitz. The Picard-Lindel\"of theorem does not guarantee uniqueness, and the explicit solutions establish its actual failure.

The ensuing controversy has concerned, among other things, the geometrical and dynamical peculiarities of the dome, the legitimacy of the idealizations involved, and the status of perfect constraints in classical mechanics \citep{Malament2008,Wilson2009,Fletcher2012}. Particularly relevant here is the strategy adopted by \citet{Fletcher2012}: rather than confining the discussion to the original mechanical model, Fletcher investigates other physical realizations of the same mathematical phenomenon. In electrostatics, for instance, a prescribed spherically symmetric charge density proportional to $r^{-1/2}$ produces an electric field proportional to $r^{1/2}$, such that a suitable test charge obeys Eq.~(\ref{eq:dome}). Norton (2008, p.~790) also mentions the point-charge construction. Fletcher also constructs an example involving an ideal electric dipole for which the source charge density is continuous and later extends the investigation to special and general relativity \citep{Fletcher2017}. More recently, \citet{Berry2025} has considered a generalization to non-conservative forces.

The significance of these extensions lies in broadening the scope of Norton's challenge to classical determinism. Responses that appeal to specific features of the mechanical construction, such as the role of perfect constraints \citep{Wilson2009}, may account for the apparent failure of determinism in the dome example. However, the fact that the same mathematical mechanism can be realized in different physical domains raises a more general problem. Hence, the question of how to assess such failures of determinism cannot be settled by an analysis of the peculiarities of any one physical model alone.

Motivated by these considerations, we extend the investigation of Lipschitz indeterminism to magnetostatics. As in Norton's original construction, the method is essentially one of reverse engineering: we start from a force law capable of giving rise to non-unique motion, construct a field profile producing such a force, and use the field equations to determine the corresponding source distribution. In his concluding remarks, \citet{Fletcher2012} explicitly identifies the conditions under which electromagnetic forces fail to be Lipschitz as a subject for further inquiry. We pursue this suggestion by considering, first, the magnetic Lorentz force on a point charge and, second, the force on an ideal magnetic dipole.

\section{A point charge in a magnetic field \label{sec:charge}}

A straightforward magnetic analog of Norton's construction faces an apparent difficulty: the magnetic Lorentz force $q\vct\times\B$ does not perform work. For a particle of mass $m$, the speed is conserved, and a particle initially at rest must remain at rest. The question is whether a magnetic field can nevertheless give rise to non-unique trajectories of a particle with non-zero initial velocity.
 
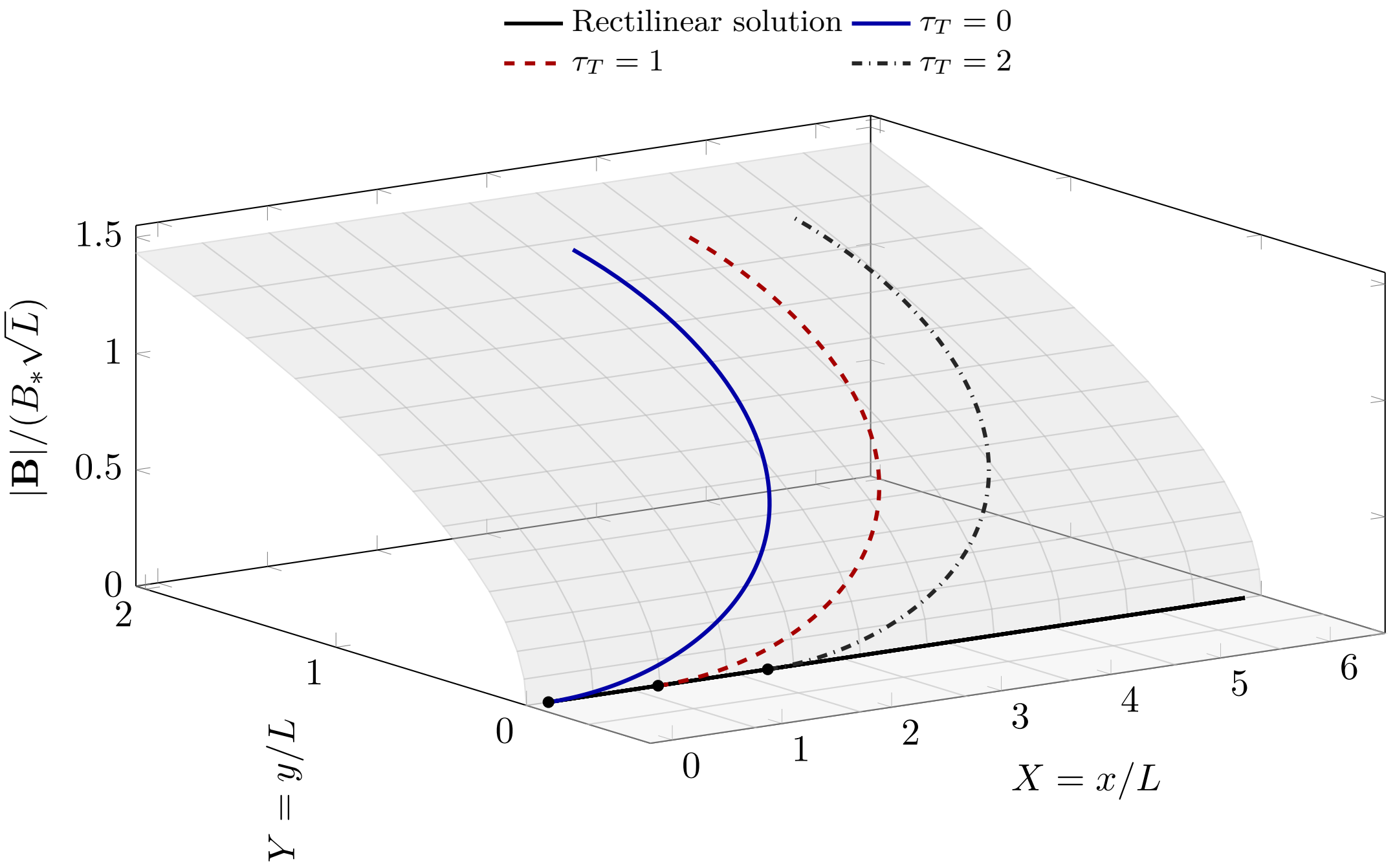
\begin{figure}[!tbp]
\centering
\begin{tikzpicture}
\begin{axis}[
width=0.92\linewidth,height=8cm,
view={-35}{28},
xmin=-0.2,xmax=6.5,ymin=-0.65,ymax=2.05,zmin=0,zmax=1.55,
xlabel={$X=x/L$},ylabel={$Y=y/L$},zlabel={$|\mathbf B|/(B_*\sqrt L)$},
xtick={0,1,2,3,4,5,6},ytick={0,1,2},ztick={0,0.5,1,1.5},
axis lines=box,grid=none,clip=false,
legend style={at={(0.5,1.04)},anchor=south,font=\footnotesize,draw=none,fill=none},legend columns=2,legend cell align=left,
ylabel style={rotate=0},
]
\addplot3[surf,shader=flat,draw=black!20,fill=black!5,opacity=0.55,domain=-0.2:6.5,y domain=-0.65:0,samples=8,samples y=3,forget plot] ({x},{y},{0});
\addplot3[surf,shader=flat,draw=black!24,fill=black!12,opacity=0.5,domain=-0.2:6.5,y domain=0:1.43178,samples=12,samples y=14,forget plot] ({x},{y*y},{y});
\addplot3[black,solid,line width=1.1pt,domain=0:6.35,samples=2] ({x},{0},{0});
\addlegendentry{Rectilinear solution}
\addplot3[blue!65!black,solid,very thick,mark=none] coordinates {(0.000000,0.000000,0.000000) (0.039890,0.000000,0.000000) (0.079779,0.000000,0.000000) (0.119669,0.000001,0.001000) (0.159559,0.000005,0.002236) (0.199448,0.000011,0.003317) (0.239338,0.000023,0.004796) (0.279228,0.000042,0.006481) (0.319117,0.000072,0.008485) (0.359007,0.000115,0.010724) (0.398896,0.000176,0.013266) (0.438786,0.000257,0.016031) (0.478676,0.000365,0.019105) (0.518565,0.000502,0.022405) (0.558454,0.000675,0.025981) (0.598344,0.000890,0.029833) (0.638233,0.001152,0.033941) (0.678121,0.001469,0.038328) (0.718010,0.001846,0.042965) (0.757898,0.002291,0.047864) (0.797785,0.002813,0.053038) (0.837671,0.003419,0.058472) (0.877556,0.004119,0.064179) (0.917439,0.004920,0.070143) (0.957321,0.005833,0.076374) (0.997201,0.006868,0.082873) (1.037078,0.008035,0.089638) (1.076951,0.009344,0.096664) (1.116821,0.010807,0.103957) (1.156685,0.012436,0.111517) (1.196544,0.014242,0.119340) (1.236397,0.016238,0.127428) (1.276241,0.018437,0.135783) (1.316075,0.020851,0.144399) (1.355899,0.023496,0.153284) (1.395710,0.026385,0.162435) (1.435507,0.029532,0.171849) (1.475286,0.032952,0.181527) (1.515046,0.036662,0.191473) (1.554784,0.040676,0.201683) (1.594497,0.045011,0.212158) (1.634181,0.049684,0.222899) (1.673833,0.054711,0.233904) (1.713448,0.060111,0.245175) (1.753021,0.065901,0.256712) (1.792549,0.072099,0.268513) (1.832024,0.078725,0.280580) (1.871442,0.085797,0.292911) (1.910795,0.093335,0.305508) (1.950077,0.101359,0.318369) (1.989279,0.109890,0.331497) (2.028393,0.118949,0.344890) (2.067409,0.128556,0.358547) (2.106318,0.138734,0.372470) (2.145108,0.149504,0.386657) (2.183768,0.160890,0.401111) (2.222286,0.172914,0.415829) (2.260646,0.185600,0.430813) (2.298834,0.198971,0.446062) (2.336835,0.213053,0.461577) (2.374630,0.227868,0.477355) (2.412201,0.243443,0.493399) (2.449529,0.259804,0.509710) (2.486590,0.276975,0.526284) (2.523363,0.294984,0.543124) (2.559822,0.313857,0.560229) (2.595941,0.333622,0.577600) (2.631690,0.354305,0.595235) (2.667038,0.375936,0.613136) (2.701952,0.398543,0.631303) (2.736395,0.422154,0.649734) (2.770331,0.446799,0.668430) (2.803716,0.472507,0.687391) (2.836505,0.499310,0.706619) (2.868652,0.527237,0.726111) (2.900103,0.556319,0.745868) (2.930802,0.586588,0.765890) (2.960688,0.618075,0.786177) (2.989696,0.650814,0.806730) (3.017754,0.684837,0.827549) (3.044784,0.720176,0.848632) (3.070702,0.756865,0.869980) (3.095414,0.794939,0.891594) (3.118820,0.834432,0.913472) (3.140808,0.875378,0.935616) (3.161256,0.917813,0.958026) (3.180026,0.961773,0.980700) (3.196967,1.007293,1.003640) (3.211909,1.054410,1.026845) (3.224661,1.103160,1.050314) (3.235005,1.153583,1.074050) (3.242690,1.205714,1.098050) (3.247429,1.259592,1.122315) (3.248883,1.315256,1.146846) (3.246649,1.372746,1.171642) (3.240242,1.432099,1.196703) (3.229060,1.493357,1.222030) (3.212342,1.556559,1.247621) (3.189093,1.621746,1.273478) (3.157949,1.688960,1.299600)};
\addlegendentry{$\tau_T=0$}
\addplot3[red!65!black,dashed,very thick,mark=none] coordinates {(1.000000,0.000000,0.000000) (1.039890,0.000000,0.000000) (1.079779,0.000000,0.000000) (1.119669,0.000001,0.001000) (1.159559,0.000005,0.002236) (1.199448,0.000011,0.003317) (1.239338,0.000023,0.004796) (1.279228,0.000042,0.006481) (1.319117,0.000072,0.008485) (1.359007,0.000115,0.010724) (1.398896,0.000176,0.013266) (1.438786,0.000257,0.016031) (1.478676,0.000365,0.019105) (1.518565,0.000502,0.022405) (1.558454,0.000675,0.025981) (1.598344,0.000890,0.029833) (1.638233,0.001152,0.033941) (1.678121,0.001469,0.038328) (1.718010,0.001846,0.042965) (1.757898,0.002291,0.047864) (1.797785,0.002813,0.053038) (1.837671,0.003419,0.058472) (1.877556,0.004119,0.064179) (1.917439,0.004920,0.070143) (1.957321,0.005833,0.076374) (1.997201,0.006868,0.082873) (2.037078,0.008035,0.089638) (2.076951,0.009344,0.096664) (2.116821,0.010807,0.103957) (2.156685,0.012436,0.111517) (2.196544,0.014242,0.119340) (2.236397,0.016238,0.127428) (2.276241,0.018437,0.135783) (2.316075,0.020851,0.144399) (2.355899,0.023496,0.153284) (2.395710,0.026385,0.162435) (2.435507,0.029532,0.171849) (2.475286,0.032952,0.181527) (2.515046,0.036662,0.191473) (2.554784,0.040676,0.201683) (2.594497,0.045011,0.212158) (2.634181,0.049684,0.222899) (2.673833,0.054711,0.233904) (2.713448,0.060111,0.245175) (2.753021,0.065901,0.256712) (2.792549,0.072099,0.268513) (2.832024,0.078725,0.280580) (2.871442,0.085797,0.292911) (2.910795,0.093335,0.305508) (2.950077,0.101359,0.318369) (2.989279,0.109890,0.331497) (3.028393,0.118949,0.344890) (3.067409,0.128556,0.358547) (3.106318,0.138734,0.372470) (3.145108,0.149504,0.386657) (3.183768,0.160890,0.401111) (3.222286,0.172914,0.415829) (3.260646,0.185600,0.430813) (3.298834,0.198971,0.446062) (3.336835,0.213053,0.461577) (3.374630,0.227868,0.477355) (3.412201,0.243443,0.493399) (3.449529,0.259804,0.509710) (3.486590,0.276975,0.526284) (3.523363,0.294984,0.543124) (3.559822,0.313857,0.560229) (3.595941,0.333622,0.577600) (3.631690,0.354305,0.595235) (3.667038,0.375936,0.613136) (3.701952,0.398543,0.631303) (3.736395,0.422154,0.649734) (3.770331,0.446799,0.668430) (3.803716,0.472507,0.687391) (3.836505,0.499310,0.706619) (3.868652,0.527237,0.726111) (3.900103,0.556319,0.745868) (3.930802,0.586588,0.765890) (3.960688,0.618075,0.786177) (3.989696,0.650814,0.806730) (4.017754,0.684837,0.827549) (4.044784,0.720176,0.848632) (4.070702,0.756865,0.869980) (4.095414,0.794939,0.891594) (4.118820,0.834432,0.913472) (4.140808,0.875378,0.935616) (4.161256,0.917813,0.958026) (4.180026,0.961773,0.980700) (4.196967,1.007293,1.003640) (4.211909,1.054410,1.026845) (4.224661,1.103160,1.050314) (4.235005,1.153583,1.074050) (4.242690,1.205714,1.098050) (4.247429,1.259592,1.122315) (4.248883,1.315256,1.146846) (4.246649,1.372746,1.171642) (4.240242,1.432099,1.196703) (4.229060,1.493357,1.222030) (4.212342,1.556559,1.247621) (4.189093,1.621746,1.273478) (4.157949,1.688960,1.299600)};
\addlegendentry{$\tau_T=1$}
\addplot3[black!85,dashdotted,very thick,mark=none] coordinates {(2.000000,0.000000,0.000000) (2.039890,0.000000,0.000000) (2.079779,0.000000,0.000000) (2.119669,0.000001,0.001000) (2.159559,0.000005,0.002236) (2.199448,0.000011,0.003317) (2.239338,0.000023,0.004796) (2.279228,0.000042,0.006481) (2.319117,0.000072,0.008485) (2.359007,0.000115,0.010724) (2.398896,0.000176,0.013266) (2.438786,0.000257,0.016031) (2.478676,0.000365,0.019105) (2.518565,0.000502,0.022405) (2.558454,0.000675,0.025981) (2.598344,0.000890,0.029833) (2.638233,0.001152,0.033941) (2.678121,0.001469,0.038328) (2.718010,0.001846,0.042965) (2.757898,0.002291,0.047864) (2.797785,0.002813,0.053038) (2.837671,0.003419,0.058472) (2.877556,0.004119,0.064179) (2.917439,0.004920,0.070143) (2.957321,0.005833,0.076374) (2.997201,0.006868,0.082873) (3.037078,0.008035,0.089638) (3.076951,0.009344,0.096664) (3.116821,0.010807,0.103957) (3.156685,0.012436,0.111517) (3.196544,0.014242,0.119340) (3.236397,0.016238,0.127428) (3.276241,0.018437,0.135783) (3.316075,0.020851,0.144399) (3.355899,0.023496,0.153284) (3.395710,0.026385,0.162435) (3.435507,0.029532,0.171849) (3.475286,0.032952,0.181527) (3.515046,0.036662,0.191473) (3.554784,0.040676,0.201683) (3.594497,0.045011,0.212158) (3.634181,0.049684,0.222899) (3.673833,0.054711,0.233904) (3.713448,0.060111,0.245175) (3.753021,0.065901,0.256712) (3.792549,0.072099,0.268513) (3.832024,0.078725,0.280580) (3.871442,0.085797,0.292911) (3.910795,0.093335,0.305508) (3.950077,0.101359,0.318369) (3.989279,0.109890,0.331497) (4.028393,0.118949,0.344890) (4.067409,0.128556,0.358547) (4.106318,0.138734,0.372470) (4.145108,0.149504,0.386657) (4.183768,0.160890,0.401111) (4.222286,0.172914,0.415829) (4.260646,0.185600,0.430813) (4.298834,0.198971,0.446062) (4.336835,0.213053,0.461577) (4.374630,0.227868,0.477355) (4.412201,0.243443,0.493399) (4.449529,0.259804,0.509710) (4.486590,0.276975,0.526284) (4.523363,0.294984,0.543124) (4.559822,0.313857,0.560229) (4.595941,0.333622,0.577600) (4.631690,0.354305,0.595235) (4.667038,0.375936,0.613136) (4.701952,0.398543,0.631303) (4.736395,0.422154,0.649734) (4.770331,0.446799,0.668430) (4.803716,0.472507,0.687391) (4.836505,0.499310,0.706619) (4.868652,0.527237,0.726111) (4.900103,0.556319,0.745868) (4.930802,0.586588,0.765890) (4.960688,0.618075,0.786177) (4.989696,0.650814,0.806730) (5.017754,0.684837,0.827549) (5.044784,0.720176,0.848632) (5.070702,0.756865,0.869980) (5.095414,0.794939,0.891594) (5.118820,0.834432,0.913472) (5.140808,0.875378,0.935616) (5.161256,0.917813,0.958026) (5.180026,0.961773,0.980700) (5.196967,1.007293,1.003640) (5.211909,1.054410,1.026845) (5.224661,1.103160,1.050314) (5.235005,1.153583,1.074050) (5.242690,1.205714,1.098050) (5.247429,1.259592,1.122315) (5.248883,1.315256,1.146846) (5.246649,1.372746,1.171642) (5.240242,1.432099,1.196703) (5.229060,1.493357,1.222030) (5.212342,1.556559,1.247621) (5.189093,1.621746,1.273478) (5.157949,1.688960,1.299600)};
\addlegendentry{$\tau_T=2$}
\addplot3[only marks,mark=*,mark size=1.5pt,black,forget plot] coordinates {(0,0,0) (1,0,0) (2,0,0)};
\end{axis}
\end{tikzpicture}
\caption{Three-dimensional representation of the magnetostatic field profile together with four trajectories sharing the same initial data. The dimensionless coordinates are $X=x/L$ and $Y=y/L$, with the characteristic length scale $L=(v_0/\beta)^{2/3}$. The vertical axis represents the dimensionless field strength $|\B|/(B_*\sqrt{L})=\sqrt{Y_+}$. While one solution remains rectilinear along the $X$-axis, the others depart from it at dimensionless times $\tau_T=v_0T/L=0,1,2$. For visualization, the trajectories are lifted onto the graph of the field strength; the vertical coordinate thus represents magnetic field strength rather than spatial position.}
\label{fig:magnetic-field-trajectories-3d}
\end{figure}

Consider a positive test charge $q$ in the static magnetic field
\begin{equation}
    \mathbf{B}(y)=
    \begin{cases}
        -B_*\sqrt{y}\,\mathbf{e}_z, & y>0,\\
        0, & y\leq 0,
    \end{cases}
    \label{eq:Bcharge}
\end{equation}
where $B_*>0$ is a constant of dimension $\mathrm{T\,m^{-1/2}}$. The field, displayed in Fig.~\ref{fig:magnetic-field-trajectories-3d}, is continuous everywhere and satisfies $\nabla\cdot\B=0$. Amp\`ere's law, $\nabla\times\B=\mu_0\J$, yields the current density
\begin{equation}
    \J(y)=\begin{cases}
        -\dfrac{B_*}{2\mu_0\sqrt y}\,\e_x,&y>0,\\[3pt]
        0,&y<0.
    \end{cases}
    \label{eq:Jcharge}
\end{equation}
The current density is locally integrable despite its divergence as $y\to 0^+$. The continuity of the magnetic field across $y=0$ ensures that no additional surface current is required. Furthermore, $\nabla\cdot\J=0$, as required for a stationary source.

Introducing the abbreviation $y_+:=\max(y,0)$, the Lorentz-force equations for motion in the $xy$-plane become
\begin{align}
    \ddot x&=-\beta\sqrt{y_+}\,\dot y,\label{eq:xcharge}\\
    \ddot y&=\beta\sqrt{y_+}\,\dot x,\label{eq:ycharge}
\end{align}
where $\beta=qB_*/m>0$. We prescribe the initial data
\begin{equation}
    x(0)=y(0)=0,\qquad \dot x(0)=v_0>0,\qquad \dot y(0)=0.
    \label{eq:ICcharge}
\end{equation}
One solution is clearly uniform rectilinear motion along the $x$-axis, given by $x(t)=v_0 t$ and $y(t)=0$. The possibility of departing from this rectilinear trajectory becomes apparent upon integrating Eq.~(\ref{eq:xcharge}), which gives\footnote{Equation~\eqref{eq:xdotcharge} can also be understood as a consequence of translational symmetry in the $x$-direction: with the choice of vector potential $\A=(2B_*/3)y_+^{3/2}\e_x$, the canonical momentum $p_x=m\dot{x}+qA_x$ is conserved.}
\begin{equation}
    \dot x=v_0-\frac{2\beta}{3}y^{3/2},\qquad y\geq 0.
    \label{eq:xdotcharge}
\end{equation}
Substitution into Eq.~(\ref{eq:ycharge}) yields
\begin{equation}
    \ddot y=\beta v_0\sqrt y-\frac{2\beta^2}{3}y^2.
    \label{eq:yreduced}
\end{equation}
The leading term is precisely of the form encountered in Norton's example.

The existence of a departing solution can be established without neglecting the second term. Since the magnetic Lorentz force is perpendicular to the instantaneous velocity, $\dot{x}^2+\dot{y}^2=v_0^2$. Together with Eq.~(\ref{eq:xdotcharge}), this gives, on the outgoing branch,
\begin{equation}
    \dot y=\sqrt{G(y)},\qquad
    G(y)=\frac{4\beta v_0}{3}y^{3/2}-\frac{4\beta^2}{9}y^3.
    \label{eq:G}
\end{equation}
For sufficiently small positive $y$, $G(y)>0$. The time required to reach $y$ from the axis is
\begin{equation}
    t-T=\int_0^y\frac{\dd s}{\sqrt{G(s)}}.
    \label{eq:quadrature}
\end{equation}
Since the integrand behaves as a constant times $s^{-3/4}$, this integral is finite and strictly increasing near the origin. Its inverse defines a departing solution with
\begin{equation}
    y(t)\sim\frac{\beta^2v_0^2}{144}(t-T)^4
    \quad\text{as }t\to T^+.
    \label{eq:yasy}
\end{equation}
In particular, $y$, $\dot y$, and $\ddot y$ vanish at the departure time. The longitudinal coordinate for $t>T$ is obtained from Eq.~(\ref{eq:xdotcharge}):
\begin{equation}
    x(t)=v_0t-\frac{2\beta}{3}\int_T^t y(s)^{3/2}\,\dd s.
    \label{eq:xbranch}
\end{equation}
For $t\leq T$, we set $y(t)=0$ and $x(t)=v_0t$. Both coordinates and their first two derivatives match at $T$. Differentiation of Eq.~(\ref{eq:G}) on the departing branch recovers Eq.~(\ref{eq:yreduced}), so these are solutions of the original Lorentz-force equations, including at the joining point. For the translation-invariant field (\ref{eq:Bcharge}), $T$ can be chosen arbitrarily. Thus, identical initial position and velocity permit rectilinear motion or a departure from that motion at an arbitrary later instant, even though the kinetic energy is exactly the same in all solutions.

Figure~\ref{fig:magnetic-field-trajectories-3d} illustrates this non-uniqueness. The three departing trajectories are obtained by numerical evaluation of the exact quadrature (\ref{eq:quadrature}) and the longitudinal motion (\ref{eq:xbranch}).

\section{An ideal magnetic dipole \label{sec:dipole}}

While the preceding example exhibits indeterminism without the spontaneous acquisition of kinetic energy, an ideal magnetic dipole allows us to reproduce Norton's original scenario more closely. The idea is to construct a magnetic field in which a dipole is initially at rest in a position of unstable equilibrium: both force and torque vanish, yet the dipole may spontaneously begin to move at an arbitrary later instant. As suggested by Fletcher's electric-dipole example, this construction is particularly interesting from the point of view of regularity. Since the force on a dipole depends on a spatial derivative of the field rather than on the field itself, non-unique motion may occur even in a continuously differentiable magnetic field generated by a continuous current density.

Consider an ideal neutral magnetic dipole of mass $M$ and permanent moment $\bm\mu$, with interaction energy $U=-\bm\mu\cdot\B$. In the usual non-relativistic point-dipole approximation, the translational force and torque are
\begin{equation}
    \mathbf F=\nabla(\bm\mu\cdot\B),\qquad
    \bm\tau=\bm\mu\times\B,
    \label{eq:dipoleforce}
\end{equation}
where the spatial gradient is taken at a fixed dipole orientation. We choose the magnetic field
\begin{equation}
    \B(x)=\left(B_c+\frac{2C}{3\mu_d}|x|^{3/2}\right)\e_z,
    \qquad B_c>0,\quad C>0,
    \label{eq:Bdipole}
\end{equation}
where $\mu_d=|\bm\mu|>0$. The field is divergence-free and its current density is
\begin{equation}
    \J(x)=-\frac{C}{\mu_0\mu_d}\sgn(x)\sqrt{|x|}\,\e_y.
    \label{eq:Jdipole}
\end{equation}
The current density is continuous everywhere and vanishes at the origin. The magnetic field is continuously differentiable, but its first derivative is not locally Lipschitz at $x=0$.

Let the dipole initially be at rest at the origin, aligned with the field, $\bm\mu=\mu_d\e_z$, and with no initial rotation. The torque vanishes for this orientation at every position; consequently, a constant orientation is a solution to the rotational equations of motion. The translational force is purely longitudinal, so initially vanishing transverse velocities can remain zero without introducing a mechanical constraint. On this invariant family of motions, the dipole equation reduces exactly to
\begin{equation}
    M\ddot x=C\sgn(x)\sqrt{|x|}.
    \label{eq:xdipole}
\end{equation}
Besides the stationary solution, Eq.~(\ref{eq:xdipole}) admits two families
\begin{equation}
    x_{T,\pm}(t)=\begin{cases}
        0,&0\leq t\leq T,\\
        \displaystyle\pm\frac{C^2}{144M^2}(t-T)^4,&t>T.
    \end{cases}
    \label{eq:xdipolesol}
\end{equation}
Each is twice continuously differentiable and satisfies the translational and rotational equations for the same initial data. The dipole can thus remain at rest or depart at an arbitrary time in either of two directions. No stability assumption is required to establish this non-uniqueness.

The energy balance, with the dipole aligned along the field and its rotational kinetic energy being zero, is
\begin{equation}
    \frac{M}{2}\dot x^2-\mu_d B_c-\frac{2C}{3}|x|^{3/2}
    =-\mu_d B_c.
    \label{eq:dipoleenergy}
\end{equation}
Unlike the point charge in Sec.~\ref{sec:charge}, the dipole can acquire kinetic energy in a static magnetic field at the expense of its interaction potential energy. There is no conflict with the vanishing power of the magnetic Lorentz force on a point charge: an ideal permanent dipole is a different test-particle model, with internal structure represented by a fixed magnetic moment. Equation~(\ref{eq:dipoleforce}) is an effective description, not a microscopic derivation of the dynamics of its constituent charges.

\begin{figure}[!htbp]
\centering

\begin{tikzpicture}
\begin{groupplot}[
    group style={group size=2 by 1,horizontal sep=1.35cm},
    width=0.435\linewidth,height=5.5cm,
    tick label style={font=\small},label style={font=\small},
    title style={font=\small,at={(0.5,1.03)},anchor=south},
    axis lines=left,clip=false]
\nextgroupplot[title={(a) Interaction potential},
    xlabel={$X=x/\ell$},ylabel={$W$},xmin=-1.85,xmax=1.85,
    ymin=-1.8,ymax=0.3,xtick={-1,0,1},ytick={-1.5,-1,-0.5,0}]
\addplot[black,thick,domain=-1.8:1.8,samples=201] {-2/3*abs(x)^1.5};
\addplot[black!55,densely dotted,domain=-1.8:1.8,samples=2] {0};
\addplot[only marks,mark=*,mark size=2pt,black] coordinates {(0,0)};
\node[font=\footnotesize,anchor=south] at (axis cs:0,0.045) {Rest};
\draw[->,thick] (axis cs:0.42,-0.48) -- (axis cs:1.03,-0.48);
\draw[->,thick] (axis cs:-0.42,-0.48) -- (axis cs:-1.03,-0.48);
\node[font=\scriptsize,anchor=north] at (axis cs:0,-0.55) {Outward force};
\nextgroupplot[title={(b) Non-unique motion},xlabel={$\tau=t/t_0$},ylabel={$X=x/\ell$},
    xmin=0,xmax=4.2,ymin=-2.2,ymax=2.2,xtick={0,1,2,3,4},ytick={-2,-1,0,1,2},
    legend style={font=\scriptsize,draw=none,fill=none,at={(0.02,0.98)},anchor=north west,inner sep=1pt},legend cell align=left]
\addplot[black,densely dotted,thick,domain=0:4.15,samples=2] {0};
\addlegendentry{Rest}
\addplot[blue!65!black,solid,very thick,domain=0:4.15,samples=121] {max(x,0)^4/144};
\addlegendentry{$\tau_T=0$}
\addplot[blue!65!black,solid,very thick,domain=0:4.15,samples=121,forget plot] {-max(x,0)^4/144};
\addplot[black!75,dashed,very thick,domain=1:4.15,samples=100] {(x-1)^4/144};
\addlegendentry{$\tau_T=1$}
\addplot[black!75,dashed,very thick,domain=1:4.15,samples=100,forget plot] {-(x-1)^4/144};
\addplot[black!75,dashdotted,very thick,domain=2:4.15,samples=100] {(x-2)^4/144};
\addlegendentry{$\tau_T=2$}
\addplot[black!75,dashdotted,very thick,domain=2:4.15,samples=100,forget plot] {-(x-2)^4/144};
\addplot[only marks,mark=*,mark size=1.5pt,black,forget plot] coordinates {(0,0) (1,0) (2,0)};
\end{groupplot}
\end{tikzpicture}

\caption{The magnetic-dipole example. (a) Dimensionless interaction potential $W=(U+\mu_d B_c)/(C\ell^{3/2})=-2|X|^{3/2}/3$ for an aligned dipole, with arrows showing the direction of the force. (b) The exact trajectories $X=\pm(\tau-\tau_T)^4/144$ for $\tau>\tau_T$, with $X=0$ before departure. Here $X=x/\ell$, $\tau=t/t_0$, and $t_0=\sqrt{M/C}\,\ell^{1/4}$, for an arbitrary length scale $\ell$. All solutions have identical initial position, velocity and orientation.}
\label{fig:magnetic_dipole}
\end{figure}
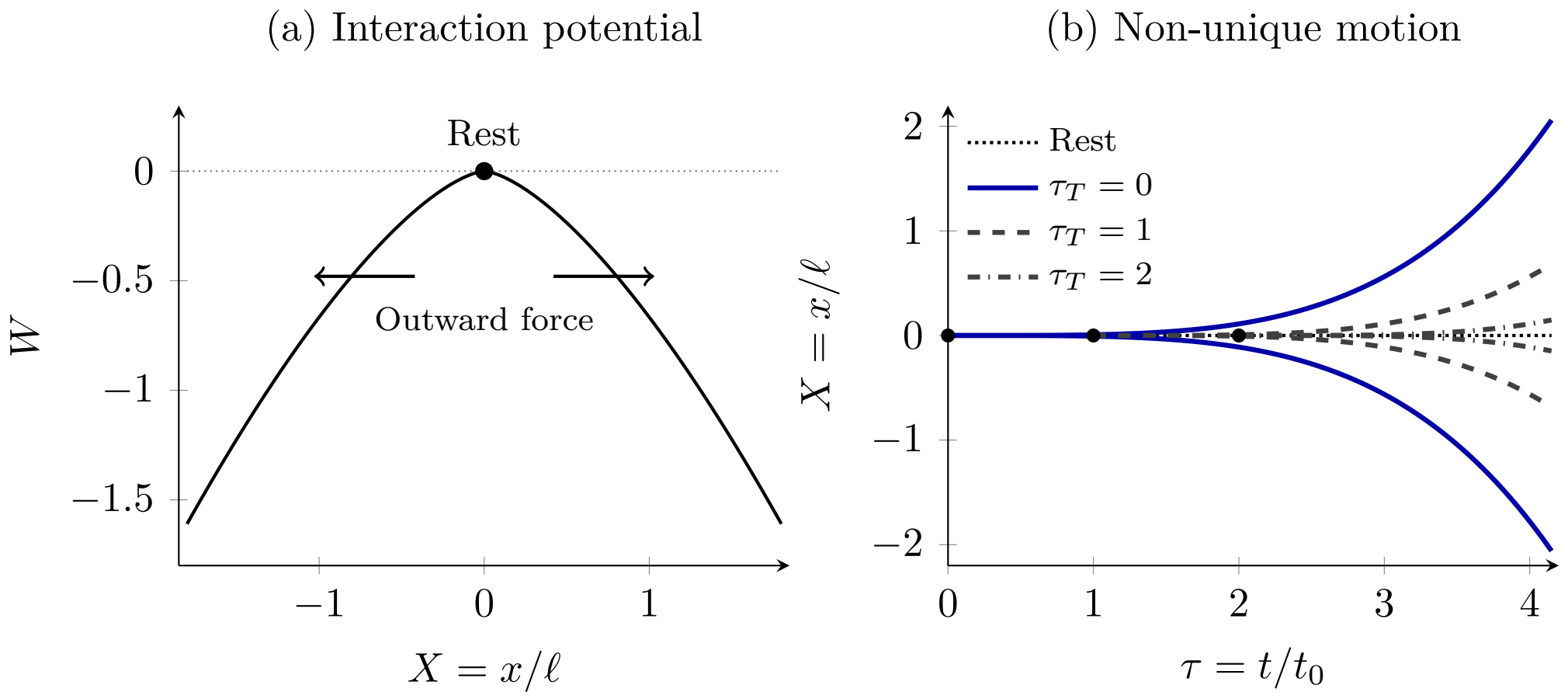

Figure~\ref{fig:magnetic_dipole}(a) shows the interaction potential for the aligned dipole, which has the same inverted $3/2$-power profile as the gravitational potential in Norton's dome. Figure~\ref{fig:magnetic_dipole}(b) displays the exact solutions (\ref{eq:xdipolesol}) for several departure times, illustrating that the initial data determine neither the time nor the direction of departure.

\section{Regularity and physical idealizations}

The two magnetic examples exploit different aspects of the electromagnetic interaction. In the first, the magnetic field itself fails to be locally Lipschitz, whereas in the second, the field is continuously differentiable, but its first derivative fails to be locally Lipschitz. This parallels the distinction between Fletcher's two electrostatic constructions. The four examples are summarized in the following table, with the regularity of the fields and the behavior of their sources referring to the vicinity of the respective initial positions.

\begin{center}
\small
\begin{tabular}{llll}
\hline
Test body & Source behavior & Field regularity & Force law \\
\hline
Electric charge & $\rho\sim r^{-1/2}$ & Continuous & $q\mathbf E$ \\
Electric dipole & $\rho\sim r^{1/2}$ & Cont. differentiable & $\nabla(\mathbf p\cdot\mathbf E)$ \\
Charge in magnetic field & $|\J|\sim y^{-1/2}$ & Continuous & $q\vct\times\B$ \\
Magnetic dipole & $|\J|\sim |x|^{1/2}$ & Cont. differentiable & $\nabla(\bm\mu\cdot\B)$ \\
\hline
\end{tabular}
\end{center}

The comparison illustrates that the regularity required for deterministic motion depends on the nature of the field-particle coupling. For a point charge, local Lipschitz continuity of the field is sufficient to ensure uniqueness, whereas for a dipole, the corresponding sufficient condition concerns the field gradient, assuming regular rotational dynamics. Note, however, that the failure of a Lipschitz condition does not in itself establish non-uniqueness. This is why the explicit construction of alternative solutions in the preceding sections is essential.\footnote{An immediate counterexample is obtained by turning Norton's dome upside down, thus transforming it into ``Norton's bowl''. The equation of motion becomes $\ddot{r}=-b\sqrt{r}$. Although the force remains non-Lipschitz at the equilibrium position, its restoring character ensures that the stationary solution is unique for the initial data $r(0)=\dot{r}(0)=0$, as follows directly from energy conservation. The same argument applies to our magnetic dipole example upon reversing the sign of the translational force. In both cases, the regularity properties of the force remain unchanged, but the non-uniqueness disappears.}

The square-root dependence, familiar from Norton's dome, is chosen for simplicity rather than necessity. In the point-charge example, replacing $\sqrt{y_+}$ by $y_+^\alpha$ with $0<\alpha<1$ gives
\begin{equation}
    \dot{x}=v_0-\frac{\beta}{1+\alpha}y^{1+\alpha},
\end{equation}
where the dimension of $\beta$ is adjusted accordingly. Conservation of kinetic energy then yields the leading behavior
\begin{equation}
    \dot{y}\sim\left(\frac{2v_0\beta}{1+\alpha}\right)^{1/2}y^{(1+\alpha)/2}.
\end{equation}
The time required to depart from the $x$-axis remains finite for every $0<\alpha<1$. Similarly, replacing $|x|^{3/2}$ with $|x|^{1+\alpha}$ in the dipole example produces an outward force proportional to $\sgn(x)|x|^\alpha$, which likewise admits solutions departing after an arbitrary waiting time. In both examples, $\alpha=1$ marks the threshold at which local Lipschitz continuity is restored and non-uniqueness disappears.

Three further remarks concerning the physical status and scope of the examples are in order.
\begin{enumerate}[label=(\roman*)]
\item {\bf Localization}. The magnetic fields considered above extend throughout space and, consequently, have infinite total magnetic energy. However, this is merely a consequence of our choice of particularly simple field profiles and is not essential to the non-uniqueness of the motion. To see this, consider the vector potentials corresponding to the two examples:
\begin{equation}
    \A_1=\frac{2B_*}{3}y_+^{3/2}\e_x,\qquad
    \A_2=\left(B_c x+\frac{4C}{15\mu_d}\sgn(x)|x|^{5/2}\right)\e_y.
\end{equation}
Let $\chi$ be a smooth function that is equal to one in a finite region containing the relevant portions of the trajectories and vanishes outside a larger bounded region. The modified magnetic fields
\begin{equation}
    \widetilde{\B}_i=\nabla\times(\chi\A_i)
\end{equation}
agree with the original fields in the region where $\chi=1$ and are divergence-free everywhere. The corresponding current densities, obtained from Amp\`ere's law, are also confined to a bounded region. The total magnetic field energy is now finite, while the relevant regularity properties of the fields and their sources are preserved. In particular, the first current density remains locally integrable, and the second is continuous.

In the point-charge example, localization restricts the possible departure times to those for which the particle is still within the region of the original field profile. This restriction does not affect the non-uniqueness of the initial-value problem. In the dipole example, the particle can remain at rest at the origin for an arbitrarily long time before departing.

\item {\bf Vacuum and sources}. In both magnetic examples, the test particle moves in a region containing the currents that generate the magnetic field. This is not an accidental feature of our constructions. In a current-free region, the magnetostatic Maxwell equations reduce to
\begin{equation}
    \nabla\cdot\B=0,\qquad \nabla\times\B=0.
\end{equation}
Consequently, the components of the magnetic field satisfy Laplace's equation and are therefore smooth, indeed real analytic. The equations of motion of both a point charge and an ideal magnetic dipole then admit locally unique solutions, provided the remaining dynamical ingredients are regular. The lack of regularity in our magnetic fields thus requires the presence of distributed currents, just as Fletcher's electrostatic constructions require distributed charges.

The sources and the test particles are idealized as interpenetrating. In particular, we neglect any non-electromagnetic interactions between them. This is an idealization of the physical situation, rather than a mathematical inconsistency of the model.

\item {\bf Scope}. Our examples establish the non-uniqueness of test-particle motion in prescribed magnetostatic fields, not the indeterminism of a fully coupled system of electromagnetic fields and matter. We have neither specified a material model for sustaining the currents nor accounted for radiation and the back-reaction of the test particles on the fields. Likewise, the ideal magnetic dipole is treated as an elementary object with a permanent magnetic moment rather than as an extended system of moving charges.

A related question concerns the behavior of the models under smooth regularization. If the regularized magnetic field still vanishes along the $x$-axis in the first example, the unique solution for the original initial data is rectilinear motion. Similarly, if the regularization preserves the vanishing force and torque at the origin in the second example, the dipole remains at rest. Whether the departing solutions can be recovered by simultaneously regularizing the fields and perturbing the initial conditions is a separate question.
\end{enumerate}
These qualifications illustrate that the discussion of the physical significance of Lipschitz indeterminism does not end with the construction of mathematically consistent examples. At the same time, they indicate that the physical assessment of such examples must be sensitive to the particular interactions and idealizations involved.

\section{Conclusion}

The two examples extend the family of Lipschitz-indeterministic models to magnetic interactions. The first shows that such indeterminism need not take the form of spontaneous departure from rest or spontaneous acquisition of kinetic energy: an already moving point charge can change its trajectory at an undetermined instant while retaining its speed. The second shows that the phenomenon can occur with a continuous source density and a continuously differentiable magnetic field because the force on the dipole involves the field gradient.

The mathematical mechanism is familiar from Norton's dome \citep{Norton2008}, but its physical realization is different. No perfect mechanical constraint, ad hoc phenomenological force law, or time-dependent external field is needed. The relevant force laws follow from standard magnetic couplings to fields satisfying the magnetostatic Maxwell equations with explicitly specified sources. The recurrence of Lipschitz indeterminism in models involving quite different physical idealizations lends further support to the criticism by \citet{Fletcher2012} of \citeauthor{Wilson2009}'s (\citeyear{Wilson2009}) diagnosis in terms of descriptive gaps in classical mechanics.

The comparison with Fletcher's examples also suggests a more systematic perspective on Lipschitz indeterminism: the decisive question is not simply whether the field or the source distribution is sufficiently regular, but whether the combination of field regularity and the form of the coupling yields a locally unique evolution for the class of systems under investigation.

\section*{Acknowledgments}

While the conception and direction of this project were human-driven, I gratefully acknowledge the substantial assistance of ChatGPT (OpenAI, GPT-6.2) in developing the mathematical details, exploring variations of the models, and preparing the manuscript. An investigation that would previously have occupied me for several weeks became a matter of hours. The responsibility for the arguments and conclusions presented here remains, of course, entirely mine.


\end{document}